\documentclass[fleqn,usenatbib]{mnras}

\usepackage{newtxtext,newtxmath}

\usepackage[T1]{fontenc}

\DeclareRobustCommand{\VAN}[3]{#2}
\let\VANthebibliography\thebibliography
\def\thebibliography{\DeclareRobustCommand{\VAN}[3]{##3}\VANthebibliography}

\usepackage{graphicx}	
\usepackage{amsmath}	
\graphicspath{{./}{figures/}}

\title[Limits on subsolar NS formation in disks]{ Microphysical Constraints on Sub-solar Mass Neutron Star Formation in Collapsar Disks }

\author[Cheong \& Rosswog]{
Patrick Chi-Kit Cheong,$^{1}$\thanks{E-mail: patrick.cheong@uni-hamburg.de}
and Stephan Rosswog$^{1,2}$
\\
$^{1}$Hamburger Sternwarte, Universit\"at Hamburg, Gojenbergsweg 112, 21029 Hamburg, Germany\\
$^{2}$The Oskar Klein Centre, Department of Astronomy, AlbaNova, Stockholm University, SE-106 91 Stockholm, Sweden
}

\date{Accepted XXX. Received YYY; in original form ZZZ}

\pubyear{\the\year{}}

\begin{document}
\label{firstpage}
\pagerange{\pageref{firstpage}--\pageref{lastpage}}
\maketitle

\begin{abstract}
    Recent analytic estimates and shearing box simulations suggest that collapsar disks can fragment into clumps that subsequently collapse into sub-solar mass neutron stars.
    We test the microphysical viability of this hypothesis using exact finite-temperature Tolman-Oppenheimer-Volkoff (TOV) solutions and general-relativistic hydrodynamics simulations with sophisticated (multi-group two-moment) neutrino transport.
    Our equilibrium models show that, across the density range explored and even for the low electron fractions adopted here ($Y_e=0.05$ -- 0.10), the elevated temperatures found in recent 3D shearing-box models ($T\gtrsim2.6\,{\rm MeV}$) cause thermal pressure to overwhelm self-gravity, preventing subsolar-mass fragments from remaining gravitationally bound in hydrostatic equilibrium under our assumptions.
    Furthermore, even if we optimistically assume the formation of cooler, initially bound sub-solar-mass fragments, our dynamical simulations show that the lowest-mass models undergo thermal bounces and do not reach neutron-star densities during the simulated evolution.
    Even for the lightest model that does reach the adopted proto-neutron-star density threshold ($M_b = 0.86\,M_\odot$), neutrino trapping delays compactification, with the central density reaching nuclear saturation only after $t_{\rm PNS} \gtrsim 3~\mathrm{s}$.
    This timescale is substantially longer than the local shear-strain timescale ($\sim 10$--$100~\mathrm{ms}$ at $100R_g$), leaving the fragments exposed to the evolving disk environment for many shear times.
    Although this comparison alone does not establish inevitable disruption, tidal stripping, fragment encounters, and inward migration will further impede their evolution toward neutron-star densities.
    Our results therefore identify finite-temperature pressure support and neutrino-mediated thermal evolution as significant obstacles to forming sub-solar-mass neutron stars through collapsar-disk fragmentation, even if self-gravity-driven fragmentation should occur.
\end{abstract}

\begin{keywords}
accretion, accretion discs --
gamma-ray burst: general --
equation of state --
neutrinos --
stars: neutron
\end{keywords}



\section{Introduction}\label{sec:intro}

The minimum mass of a neutron star (NS) that forms in a stellar collapse is a fundamental threshold, dictated by both the strong nuclear force and the thermodynamic conditions during stellar death.
The main NS formation channel is via standard core-collapse supernovae (CCSNe), but some NSs may also form via accretion-induced collapses of white dwarf stars \citep{1991ApJ...367L..19N}.
In both channels, the mass of the remnant is set by the Chandrasekhar mass \citep{1931ApJ....74...81C} of the progenitor's iron or ONeMg core, establishing a strict observational and theoretical floor at approximately $1.1\text{--}1.2~M_{\odot}$ (e.g., \cite{2018MNRAS.481.3305S, 2025PhRvL.134g1403M}).
This aligns with the observed least massive NS with $1.17~{M_{\odot}}$ in the pulsar binary PSR J0453+1559~\citep{2015ApJ...812..143M}.
Thus far, despite continuous analysis efforts of gravitational wave data (e.g., \cite{kacanja26, 2026arXiv261020276T}), no statistically significant sub-solar mass NS candidates have been identified.
While the theoretical minimum mass of a cold, stable neutron star can extend down to $\sim 0.1~M_{\odot}$ depending on the equation of state (below which the star loses gravitational binding and violently explodes \citep{1989ApJ...339..318C, 1991ApJ...369..422C}) standard astrophysical formation channels cannot reach this ultra-low-mass regime.

The potential existence of sub-solar mass compact objects is a major target for modern time-domain and multi-messenger astronomy.
An intriguing candidate is the central compact object in HESS J1731-347, for which X-ray spectral modelling yielded a gravitational mass of ($0.77^{+0.20}_{-0.17}~M_{\odot}$) \citep{2022NatAs...6.1444D}.
However, this inference depends on the adopted atmosphere model and has been challenged by subsequent spectral analysis \citep{2023ApJ...944...36A}.
Gravitational-wave observatories actively search for sub-solar mass mergers; because standard stellar evolution strictly prohibits their formation, the detection of a sub-solar mass compact object is widely considered a ``smoking gun'' for non-standard physics or evolutionary channels, such as primordial black holes \citep{2021RPPh...84k6902C}, dark black holes formed from dark-matter \citep{2018PhRvL.120x1102S} or extreme (but potentially rare) encounters between neutron stars and black holes \citep{rosswog04b, rosswog13a}.
Conversely, discovering a viable astrophysical channel for sub-solar NSs would drastically alter this paradigm and introduce a novel site for highly neutron-rich $r$-process nucleosynthesis.

Several astrophysical scenarios have been proposed to bypass the standard core-collapse mass floor.
For example, \cite{davies02} discussed whether fission processes may occur during the collapse of rapidly rotating massive stars so that the core would fragment into two or more sub-solar neutron stars rather than a single proto-neutron star\footnote{This discussion paper was triggered by the first results of a simulation study of neutron star black hole mergers that appeared only later \citep{rosswog04b}.}.
A dedicated PhD thesis on this topic, however, could not find any evidence for such a fragmentation to occur \citep{telford05}.

Early neutron star black hole merger simulations \citep{rosswog04b} showed that for stiff equations of state, a neutron star can avoid being disrupted by the black hole for many orbital revolutions because the mass transfer tends to {\em increase} the binary separation and therefore counter-acts the effect of gravitational wave emission.
Some binary encounters resulted in a sub-solar mass neutron star orbiting the black hole and periodically transferring mass without ever being disrupted.
Since mass transfer can dramatically spin up the neutron star, it seemed that the neutron star in cases was close to fissioning, see Fig.~12 in \cite{rosswog04b}.
This led the authors to speculate that, in extreme cases, the neutron star may fission into two fragments that would then be orbiting the black hole.
These simulations, however, were essentially Newtonian, and to our knowledge, no fully general relativistic simulation has found such a behaviour so far.

A study of dynamical collisions between neutron stars and stellar mass black holes \citep{rosswog13a} found an example where a neutron star survived several close encounters with the black hole without being disrupted so that at the end of the simulation a low-mass neutron star ($> 0.1$ M$_\odot$) was flung away from the black hole.

Fragmentation within collapsar accretion disks due to self-gravity is another, currently much discussed (e.g. \cite{2026ApJ..1004L..19W, 2026arXiv260623786B, 2026arXiv260925225B, 2026arXiv260936005D, 2026arXiv261020869P}), astrophysical pathway to form sub-solar NSs \citep{2007ApJ...658.1173P, 2024ApJ...971L..34M}.
Sub-solar mass neutron stars formed in this way have also been discussed in the context of gravitational wave event {\em candidates} with potentially coincident electromagnetic transients \citep{kasliwal25,hall26}.
Recently, \citet{2026MNRAS.545f1835L} explored the formation of low-mass seeds ($10^{-3}$ to $10^{-1}~\mathrm{M_{\odot}}$) via collapsar disk fragmentation.
Although the exact evolutionary pathway remains uncertain, they hypothesized that these seeds migrate, accrete, and ultimately grow into $0.01$--$0.5~\mathrm{M_{\odot}}$ clumps.
The authors argued that these clumps could successfully collapse into sub-solar mass neutron stars provided their mass exceeds the minimum stable mass of a \emph{cold} neutron star.
While \citet{2026MNRAS.545f1835L} explicitly noted that finite-temperature effects could significantly raise this mass threshold (typically above $0.5~\mathrm{M_{\odot}}$), the exact thermodynamic conditions of the clumps in the disk were unknown at the time, precluding a detailed thermal treatment in their analysis.

Concurrently, \citet{2025ApJ...991L..22C} studied collapsar disks with 3D Newtonian shearing-box simulations where they included neutrino emission, but disregarded neutrino opacity effects.
Moreover, they assumed that
 the electron fraction is set by the local balance of electron and positron capture rates, yielding a density- and temperature-dependent equilibrium value of $Y_{e, {\rm eq}}$.
They found physical fragmentation into clumps with masses ranging from $0.01$ to $2~\mathrm{M_{\odot}}$.
Because these simulated clumps reach highly neutron-rich states ($Y_e \lesssim 0.05$), the authors argued they could collapse into sub-solar mass neutron stars by directly comparing the clump masses against the \emph{cold} Chandrasekhar limit.
However, due to the macroscopic nature of the code and the absence of a nuclear matter equation of state and microphysical neutrino transport, they could not simulate the actual dynamical collapse or track the internal thermodynamic evolution of the fragments.

Motivated by these macroscopic disk models, we test the microphysical viability of this fragmentation-to-NS channel using exact Tolman-Oppenheimer-Volkoff (TOV) \citep{1939PhRv...55..364T, 1939PhRv...55..374O} equilibrium states and 1D GR$\nu$HD simulations with multigroup M1 neutrino transport.
Following the idealized theoretical framework of \cite{2026MNRAS.545f1835L}, we intentionally isolate the thermodynamic bottleneck by neglecting external rotational support (fragment spin), disk ram pressure which all would tend to stabilize matter against collapse.
This allows us to establish definitive, best-case scenarios for hydrostatic equilibrium and evaluate the true dynamical collapse timescales against the disk's destructive environment.
But, as we show below, even in this best-case scenario a collapse to a sub-solar mass neutron star does not occur.

The paper is organised as follows.
Section~\ref{sec:methods} outlines the methodology and numerical setup.
Section~\ref{sec:results} presents the simulation results, and Section~\ref{sec:conclusion} summarises our findings and discusses the implications.

\section{Methods}
\label{sec:methods}

To evaluate the viability of sub-solar mass neutron star formation, we must initialize disk fragments within the narrow thermodynamic phase space necessary for their existence.
To lower the effective Chandrasekhar mass into the sub-solar regime, $M_{\rm clump} \gtrsim M_{\rm Ch}(Y_e)$, the material must be highly neutron-rich ($Y_e \lesssim 0.1$).
This imposes competing thermodynamic constraints on the disk environment.
The gas must be sufficiently dense ($\rho \sim 10^{8} - 10^{11}~\mathrm{g/cm^3}$, \cite{2026MNRAS.545f1835L}) and hot ($T \sim 1$ MeV, \cite{2024ApJ...971L..34M}) to drive rapid electron captures, yet it needs to remain optically thin to neutrinos so that the local cooling timescale satisfies the Toomre fragmentation criterion ($t_{\rm cool} \lesssim t_{\rm dyn}$, \cite{2001ApJ...553..174G}).
Furthermore, the density must align with the midplane conditions at typical fragmentation radii ($R \sim 100 R_g$, \cite{2024ApJ...971L..34M}).
Consequently, we establish our fiducial baseline at a central rest-mass density of $\rho_c = 10^{11}$ g/cm$^3$ and $Y_e = 0.05$. 
To account for adiabatic compression heating during clump assembly, we scan central temperatures across $T_c \in [1.0, 5.0]$ MeV.
This rest-mass density is consistent with both theoretical expectations \citep{2026MNRAS.545f1835L} and recent 3D shearing-box simulations \citep{2025ApJ...991L..22C}.
While adopting $Y_e = 0.05$ represents an aggressively low, arguably extreme neutron fraction \citep{2010A&A...522A..25A, 2022A&A...663A..70F}, it aligns with the minimum range (0.042 to 0.074) reported for clumps in those 3D simulations.
We deliberately select this highly neutron-rich value to artificially minimize the effective Chandrasekhar mass, intentionally granting the collapsar fragmentation channel the most theoretically favorable conditions possible for successful collapse.

We obtain initial hydrostatic equilibrium states by solving the TOV equations.
To isolate the microphysical bottleneck, we establish an idealized, best-case scenario for collapse by neglecting rotational support (intrinsic spin) and external disk ram pressure.
We utilize the SFHo equation of state \citep{2013ApJ...774...17S}, assuming a uniform electron fraction of $Y_e = 0.05$ and $0.1$.
Rather than imposing an artificial isothermal profile, we construct each model along a constant specific entropy profile, $s = s(\rho_c, T_c, Y_e)$.
A constant entropy configuration is physically robust because the rapid dynamical timescale of clump assembly and subsequent convective mixing efficiently homogenize the specific entropy throughout the fragment.
By specifying $\rho_c$, $T_c$ and $Y_e$, we fix the entropy for the entire clump and integrate outward to the boundary.

To assess the dynamical stability and collapse trajectory of these fragments, we perturb the TOV solutions by superimposing a homologous inward velocity profile, parameterizing the infall as a fraction $\eta$ of the free-fall velocity.
Specifically, we enforce
\begin{equation}
    v_r = -\eta \left(\frac{r}{R_{\rm clump}}\right) v_{\rm ff}
    \label{eq:vrad}
\end{equation}
inside the fragment, where $v_{\rm ff} = \sqrt{2 G M_{\rm clump} / R_{\rm clump}}$.
The ambient background medium is set to a density of $\rho_{\rm floor} = 10^5$ g/cm$^3$, a temperature of $T_{\rm floor} = 0.1$ MeV, and $Y_e = 0.5$. 
The density and electron fraction floor values are adopted directly from recent 3D shearing-box simulations \citep{2025ApJ...991L..22C}. 
Furthermore, the temperature floor is deliberately set an order of magnitude lower than the ambient disk temperature.
This ensures that the simulated fragment can continue to cool radiatively without encountering an artificial numerical barrier, once again providing the most thermodynamically favorable conditions possible for a rapid collapse.

1D dynamical simulations are evolved with the general relativistic neutrino radiation magnetohydrodynamics (GR$\nu$MHD) code \texttt{Gmunu} \citep{2020CQGra..37n5015C, 2021MNRAS.508.2279C}, which solves the GR$\nu$MHD and Einstein field equations under the assumption of a conformally flat metric.
This approach recovers the exact full GR in spherically symmetric cases.
We employ multigroup, two-moment, three-species neutrino transport \citep{2023ApJS..267...38C, 2024ApJ...975..116C}, with neutrino microphysics tables provided by \texttt{NuLib} \citep{2015ApJS..219...24O}.
The system is integrated using the IMEXCB3a time integrator \citep{2015JCoPh.286..172C}, the Harten-Lax-van Leer (HLL) Riemann solver \citep{harten1983upstream}, and a third-order piecewise parabolic method (PPM) \citep{1984JCoPh..54..174C} for spatial reconstruction.
The computational domain extends over $r \in [0,1000]~{\rm km}$ with $N_r = 128$ and up to $l_{\max}=6$ mesh-refinement levels, yielding a finest grid spacing of $\Delta r \approx 122~{\rm m}$.

\section{Results}\label{sec:results}

\subsection{Hydrostatic Equilibria, Minimum Bound Mass, and Tidal Limits}

\begin{figure*}
    \centering
    \includegraphics[width=\textwidth]{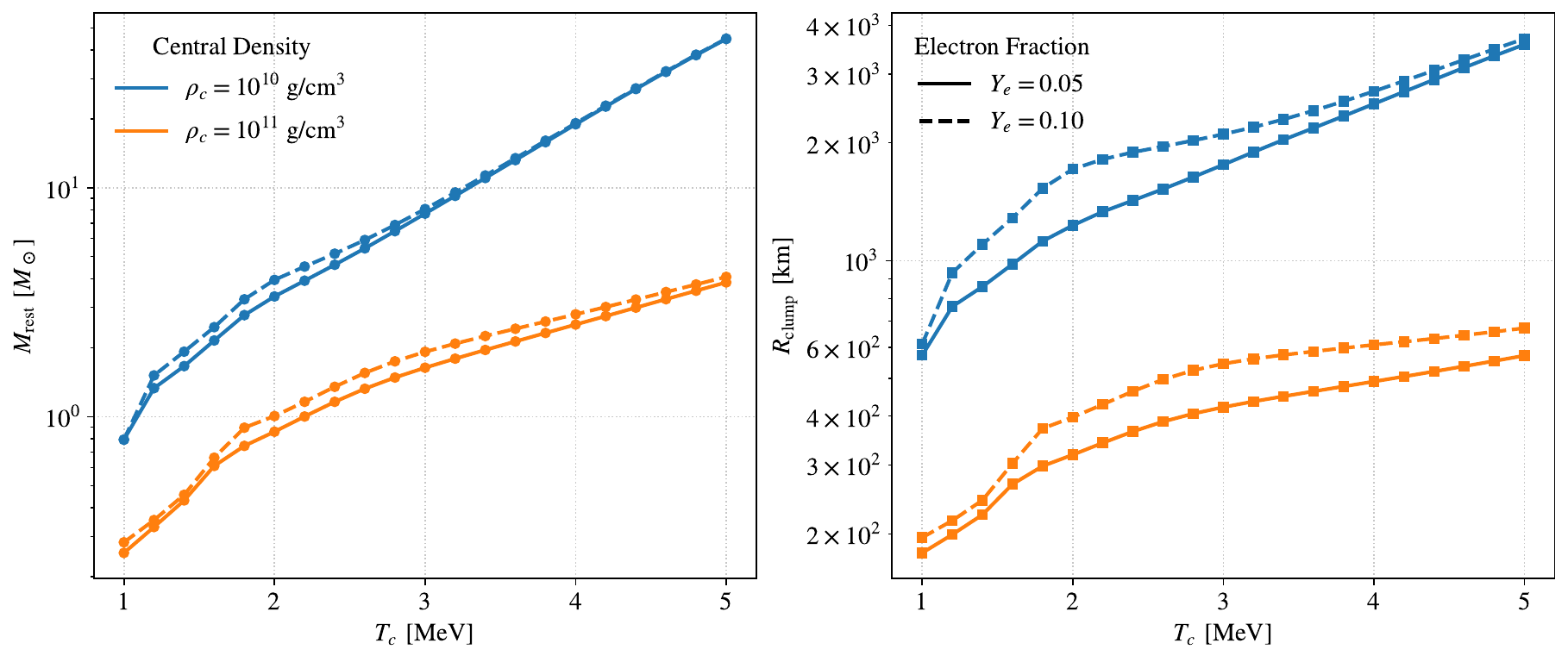}
    \caption{
        Hydrostatic TOV properties of thermalized clumps as a function of central temperature $T_c$ for different central densities $\rho_c$ and electron fractions $Y_e$. 
        \emph{Left panel:} Rest mass $M_{\rm rest}$ representing the minimum bound mass required for hydrostatic balance.
        Configurations with the same thermal quantities below these thresholds are gravitationally unbound.
        For conditions typical of collapsar disk fragmentation ($\rho_c = 10^{11}~\mathrm{g\,cm^{-3}}$, $Y_e = 0.05$--$0.1$, $T_c \sim 2.6~\mathrm{MeV}$)~\citep{2025ApJ...991L..22C}, the minimum bound mass ranges from $\sim 0.3~\mathrm{M_{\odot}}$ to $\gtrsim 1.2~\mathrm{M_{\odot}}$.
        \emph{Right panel:} Corresponding physical clump radius $R_{\rm clump}$ as a function of $T_c$.
    }
    \label{fig:tov}
\end{figure*}

We first evaluate whether the low-mass disk fragments reported in \cite{2025ApJ...991L..22C} can exist as bound hydrostatic structures under a realistic, finite-temperature equation of state.
Figure~\ref{fig:tov} displays TOV hydrostatic solutions constructed along constant-entropy profiles for varying central rest-mass densities $\rho_c$, central temperatures $T_c$, and electron fractions $Y_e$.
All models utilize the SFHo equation of state \citep{2013ApJ...774...17S}.
We omit a comparative parameter space study of different nuclear EOSs (e.g., varying stiffness or symmetry energy) because at our fiducial fragmentation densities ($\rho_c \sim 10^{11}\text{ g cm}^{-3}$), the total pressure is overwhelmingly dominated by the relativistic electron gas and radiation.
The specific properties of the strong nuclear force only become dynamically relevant at much higher densities ($\rho \gtrsim 10^{13}\text{ g cm}^{-3}$), a regime these fragments are thermodynamically prevented from reaching due to the thermal bounce demonstrated in our subsequent dynamical simulations.

Sub-solar hydrostatic solutions exist only at low thermal energies ($T_c \lesssim 2~\mathrm{MeV}$ for $\rho_c = 10^{11}~\mathrm{g\,cm^{-3}}$). 
Across our parameter scan, the absolute minimum rest mass obtained from hydrostatic equilibrium is $M_{\rm rest} \approx 0.254~\mathrm{M_{\odot}}$, which remains significantly above the ultra-low fragment masses ($\sim 0.01~\mathrm{M_{\odot}}$) reported in \cite{2025ApJ...991L..22C, 2026MNRAS.545f1835L}. 
For a fragment matched to the thermal conditions cited in \cite{2025ApJ...991L..22C} ($\rho_c \approx 10^{11}~\mathrm{g\,cm^{-3}}$, $T_c \gtrsim 2.6~\mathrm{MeV}$, and $Y_e \sim 0.05$), hydrostatic equilibrium yields a configuration with $R_{\rm clump} \approx 387~\mathrm{km}$ and a rest mass of $M_{\rm rest} = 1.3244~\mathrm{M_{\odot}}$, which is however super-solar. 

Crucially, these TOV sequences define the \emph{minimally bound} hydrostatic states for the given thermodynamic parameters. 
At a fixed central density and temperature, any configuration truncated at a lower mass possesses insufficient self-gravity to balance its internal thermal pressure, rendering it gravitationally unbound and prone to rapid thermal expansion upon formation.

The survival of a fragment is strongly constrained by the central black hole's tidal field.
For a fragment of gravitating mass $M^{\rm grav}_{\rm clump}$ on a nearly circular orbit of radius $r$ around a central black hole, the characteristic Hill radius in the Newtonian limit is
\begin{equation}
    \label{eq:hill_radius}
    R_{\rm H}(r) \approx r
    \left(\frac{M^{\rm grav}_{\rm clump}}{3M_{\rm BH}}\right)^{1/3},
\end{equation}
assuming $M_{\rm clump} \ll M_{\rm BH}$.
A fragment whose physical radius approaches or exceeds $R_{\rm H}$ is susceptible to tidal stripping, whereas satisfying $R_{\rm clump}<R_{\rm H}$ provides an approximate criterion for remaining within its Hill radius, but does not guarantee survival against other disruptive processes.

\begin{figure}
    \centering
    \includegraphics[width=\columnwidth]{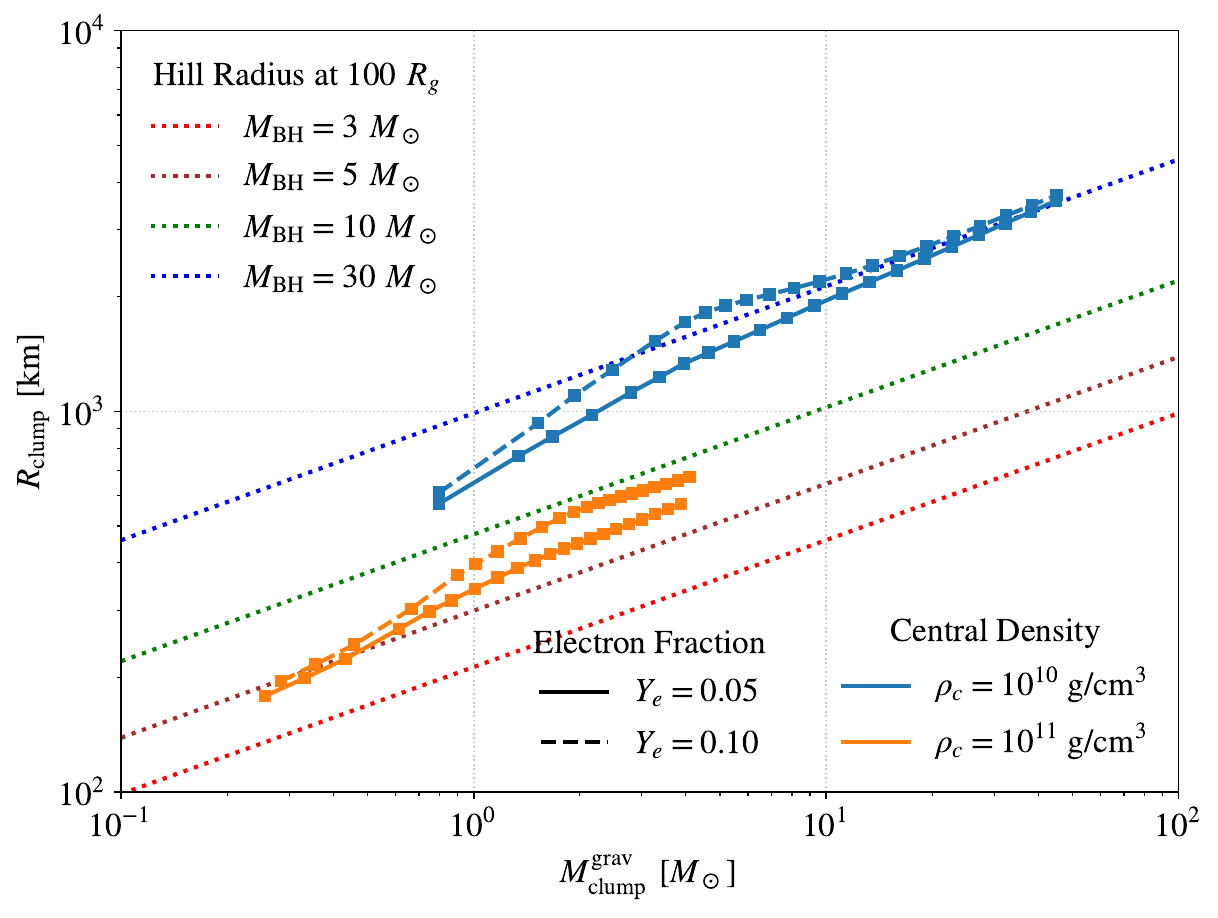}
    \caption{
        Mass-radius relation for hydrostatic sub-solar-mass fragments compared with the Hill-radius criterion at an orbital distance of $100R_g$.
        The colored markers and lines denote TOV solutions for varying central densities ($\rho_c = 10^{10}$ and $10^{11}~{\rm g\,cm^{-3}}$) and electron fractions ($Y_e = 0.05$ and $0.10$).
        The dotted lines indicate the Hill radius at $100R_g$ for central black holes with masses $M_{\rm BH} = 3, 5, 10,$ and $30~M_\odot$.
        Configurations positioned above a given curve have physical radii exceeding their nominal Hill radii ($R_{\rm clump} > R_{\rm H}$) and are therefore vulnerable to tidal stripping at the assumed orbital location.
        Notably, the lower-density configurations ($\rho_c = 10^{10}~ {\rm g\,cm^{-3}}$) exceed this threshold for black holes with $M_{\rm BH} \leq 10~M_\odot$, suggesting a potential tidal-survival bottleneck during fragment assembly before they reach more compact configurations.
        For a fiducial $M_{\rm BH}=3$--$5~M_\odot$ collapsar, nearly all plotted sub-solar-mass configurations exceed the Hill-radius threshold.
        These comparisons indicate that tidal effects may strongly constrain fragment formation and survival, although their subsequent evolution is required to determine whether they are actually disrupted.
    }
    \label{fig:tid}
\end{figure}

For typical collapsar models ($M_{\rm BH} \sim 3$--$30~M_\odot$), fragmentation is generally assumed to occur at roughly $100R_g$ ($\approx 443$--$4431~{\rm km}$) \citep{2024ApJ...971L..34M}, where $R_g=GM_{\rm BH}/c^2$.
At this fiducial orbital radius, the Hill radius becomes
\begin{equation}
    R_{\rm H}(100R_g) \approx 100~R_g
    \left(\frac{M_{\rm clump}^{\rm grav}}{3M_{\rm BH}}\right)^{1/3}.
\end{equation}
Figure~\ref{fig:tid} compares the mass-radius relation of our hydrostatic fragment models with this nominal Hill-radius criterion.
Configurations lying above the corresponding curves exceed their nominal Hill radii and are therefore vulnerable to tidal stripping.
As shown, the lower-density configurations ($\rho_c=10^{10}~{\rm g\,cm^{-3}}$) exceed this threshold for central black holes with $M_{\rm BH}\lesssim 10~M_\odot$.
Because fragments must evolve from their initial assembly states before reaching more compact configurations ($\rho_c=10^{11}~{\rm g\,cm^{-3}}$), this comparison suggests a potential tidal-survival bottleneck during their formation.
For fiducial $M_{\rm BH}=3$--$5~M_\odot$ collapsars, nearly all plotted sub-solar-mass configurations exceed the nominal Hill-radius threshold.
Only some of the more compact configurations ($\rho_c = 10^{11}~{\rm g\,cm^{-3}}$) around more massive black holes, $M_{\rm BH}\gtrsim10~M_\odot$, lie within their nominal Hill radii.
These comparisons indicate that the formation and survival of extended fragments may be strongly constrained by the central tidal field, although their subsequent evolution is required to determine whether they are actually disrupted.

\subsection{Dynamical Evolution and Forced Collapse}

To test whether external dynamic compression can induce collapse in these pressure-supported structures, we perform GR$\nu$HD simulations using models with $\rho_c = 10^{11}~\mathrm{g\,cm^{-3}}$ and $Y_e = 0.05$.
We initialize these runs by superimposing a homologous inward velocity profile corresponding to $20\%$ of the free-fall velocity ($\eta = 0.2$, see Eq.~\ref{eq:vrad}).

\begin{figure*}
    \centering
    \includegraphics[width=\textwidth]{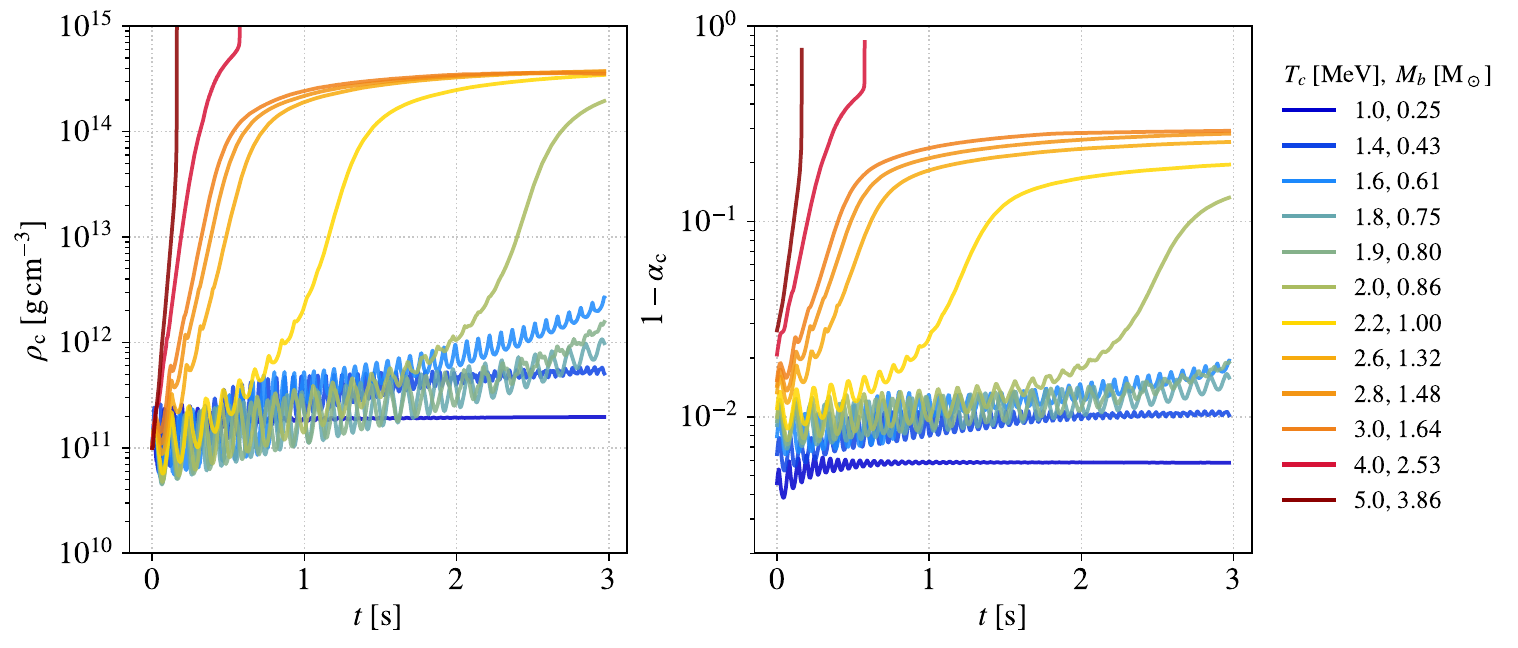}
    \caption{
        Time evolution of the central rest-mass density $\rho_c$ (left panel) and central metric perturbation $1 - \alpha_c$ (right panel) for GR$\nu$HD simulations initialized with an inward velocity field at $20\%$ of free-fall velocity ($\eta = 0.2$).
        Ultra-low-mass sub-solar fragments ($M_b \le 0.75 M_\odot$, $T_c \le 1.8\text{ MeV}$) undergo a thermal bounce and settle into extremely slowly contracting density oscillations.
        The marginal sub-solar model ($M_b = 0.86 M_\odot$, $T_c = 2.0\text{ MeV}$) and intermediate-mass models ($M_b \in [1.00, 1.64] M_\odot$) do exhibit contraction toward proto-neutron star densities ($\rho_c \sim 10^{14}\text{ g cm}^{-3}$), but neutrino trapping severely delays this process over $\sim 1\text{--}2\text{ s}$, which is two orders of magnitude slower than disk tidal shearing.
        Highly thermalized, supra-massive fragments ($M_b \ge 2.53 M_\odot$, $T_c \ge 4.0\text{ MeV}$) undergo delayed or prompt runaway collapse to black holes ($1 - \alpha_c \to 1$).
    }
    \label{fig:rho_c}
\end{figure*}

Figure~\ref{fig:rho_c} illustrates the temporal evolution of the central rest-mass density $\rho_c$ and the central metric perturbation $1-\alpha_c$, where $\alpha_c$ is the central lapse function. 
Low-mass-end sub-solar configurations ($T_c \le 1.8~\mathrm{MeV}, M_b \le 0.75~\mathrm{M_{\odot}}$) fail to undergo runaway collapse ($\rho_c \gtrsim 10^{14}~{\rm g / cm^3}$) within the simulated timescale; instead, the inward momentum is cushioned by thermal pressure, resulting in bounded radial oscillations that gradually transition into an extremely slow contraction.
In contrast, the marginal sub-solar model ($T_c = 2.0~\mathrm{MeV}, M_b = 0.86~\mathrm{M_{\odot}}$) and intermediate-mass models ($2.2~\mathrm{MeV} \le T_c \le 3.0~\mathrm{MeV}$, corresponding to $1.0~\mathrm{M_{\odot}} \le M_b \le 1.64~\mathrm{M_{\odot}}$) do exhibit sustained contraction. 
For these models, central densities steadily increase toward nuclear saturation density ($\rho_{\rm nuc} \sim 2 \times 10^{14}~\mathrm{g\,cm^{-3}}$), but neutrino trapping severely stalls the process, extending the contraction timescale to $\sim 1\text{--}2.0~\mathrm{s}$. 

For supra-massive, thermally inflated fragments ($T_c \ge 4.0~\mathrm{MeV}, M_b \ge 2.53~\mathrm{M_{\odot}}$), self-gravity eventually dominates, though the collapse pathway depends on the degree of thermal support.
The $T_c = 4.0~\mathrm{MeV}$ model initially forms a metastable proto-neutron star sustained for $\sim 0.5~\mathrm{s}$ by intense thermal pressure, before ongoing envelope accretion and neutrino cooling inevitably trigger delayed collapse to a black hole.
Conversely, the extreme $T_c = 5.0~\mathrm{MeV}$ model undergoes prompt collapse to a black hole within $t \lesssim 0.2~\mathrm{s}$.

Although our idealized initial conditions neglect external ram pressure and continued mass accretion from the ambient disk, these effects could modify the subsequent evolution of the fragments.
Accretion can thermalize kinetic energy at the fragment boundary, potentially increasing the entropy and inflating its outer layers if the deposited energy cannot be radiated efficiently.
Conversely, mass growth can strengthen self-gravity, while ram pressure may provide additional confinement.
The net effect on compactification therefore depends on the coupled thermal and hydrodynamic evolution and is not quantified in our present models.

Because macroscopic accretion disk models frequently assume that fragments collapse dynamically on the local free-fall timescale ($t_{\rm ff}$), we also tested extreme dynamic initial conditions by imposing nearly full free-fall velocity field ($\eta = 0.8$, see Eq.~\ref{eq:vrad}). 
As detailed in Appendix~\ref{app:forced_collapse}, rather than accelerating compactification, the influx of kinetic energy thermalized via strong shocks at the core. 
This created a violent, adiabatic pressure spike that dynamically unbound the sub-solar fragment. 
This behavior demonstrates that assuming rapid free-fall collapse for thermalized, pressure-supported fragments is physically self-defeating.

Furthermore, to definitively eliminate the possibility that this failure to collapse is an artifact of our initially centrally condensed profiles, we tested uniform-density limiting cases (detailed in Appendix~\ref{app:uniform_density}). 
We initialized these structures at the disk's ambient temperature floor ($T = 1~\mathrm{MeV}$) to represent an idealized, ``cold'' assembly scenario where the clump miraculously forms without any localized shock-heating.
Even when the initial mass is perfectly compacted to maximize self-gravity under these maximally optimistic thermal conditions, ultra-low-mass clumps still undergo a permanent thermal bounce, while marginal sub-solar models stall at neutrino-trapping densities for $\gtrsim 1.5~\mathrm{s}$. 

\subsection{\label{sec:threats}Potential Fragment Disruptions during the collapse process}

Several macroscopic studies have proposed the formation of sub-solar-mass neutron stars from fragments in collapsar disks \citep{2024ApJ...971L..34M, 2025ApJ...991L..22C, 2026MNRAS.545f1835L}.
However, the subsequent evolution of these fragments is not necessarily described by the dynamical collapse timescale commonly adopted in macroscopic treatments.
In our GR$\nu$HD simulations, the lightest model that reaches proto-NS densities, with $T_c = 2~{\rm MeV}$ and $M_b = 0.86~M_\odot$, takes $t_{\rm PNS} \gtrsim 3~{\rm s}$ to reach a central density of $\rho_c \simeq \rho_{\rm sat} \approx 2\times10^{14}~{\rm g\,cm^{-3}}$.
The lower-mass models do not reach this density during the simulated interval.
Thus, among our sub-solar models, even the successful case requires a much longer time to reach proto-NS densities than the characteristic dynamical timescale of the initial clump.
The eventual fate of the lower-mass models remains undetermined by their simulated evolution.

A fragment must survive its surrounding disk environment throughout this prolonged evolution to reach proto-NS densities.
Several processes could potentially interfere with its compactification, as discussed below.

First, a fragment embedded in a differentially rotating disk is continuously exposed to shear.
For a Keplerian disk, the local angular velocity satisfies $\Omega=(GM_{\rm BH}/r^3)^{1/2}$ in the Newtonian limit.
The characteristic time for order-unity shear deformation of a roughly spherical clump can be estimated as \citep{1965MNRAS.130..125G, 2010ApJS..189..142S}
\begin{equation}
    t_{\rm shear} \sim \frac{1}{q\Omega},
    \qquad q \equiv -\frac{{\rm d}\ln\Omega}{{\rm d}\ln r}
    = \frac{3}{2}.
\end{equation}
At a fiducial orbital radius of $r=100R_g$, where $R_g=GM_{\rm BH}/c^2$, this becomes
\begin{equation}
    t_{\rm shear}(100R_g)
    \sim \frac{GM_{\rm BH}}{1.5c^3}\,100^{3/2}
    \sim 10\text{--}100~{\rm ms},
\end{equation}
for $M_{\rm BH}=3\text{--}30~M_\odot$.
Consequently, the model that reaches proto-NS densities remains exposed to differential shear for at least $\sim 30$--$300$ characteristic shear-strain times, if it remains near this fiducial radius throughout its evolution.
This comparison does not imply that the fragment must be disrupted within a single shear time, since sufficiently compact, self-gravitating fragments may survive within their Hill radii.
Nevertheless, it illustrates the prolonged exposure of slowly contracting fragments to the evolving disk environment.

Second, interactions between neighboring fragments could modify their evolution.
Based on their simulated clump population, \citet{2025ApJ...991L..22C} estimate a characteristic merger timescale that is comparable to the clump dynamical timescale to within roughly an order of magnitude.
Their estimate gives
\begin{equation}
    t_{\rm ff} \sim \frac{1}{\sqrt{G\rho_{\rm clump}}}
    \sim 12~{\rm ms},
\end{equation}
for a representative clump density of $\rho_{\rm clump}\sim10^{11}~{\rm g\,cm^{-3}}$, with $t_{\rm merger}\gtrsim t_{\rm ff}$ typically.
This estimate depends on the clump population, their sizes, and their relative velocities, and should not be interpreted as a universal merger time for the fragments considered here.
Although \citet{2025ApJ...991L..22C} did not observe clump mergers before their simulations terminated at the onset of runaway collapse, they suggest that mergers could become important shortly thereafter.
In our models, the much longer time required to reach proto-NS densities may allow more opportunities for fragment encounters.
Such encounters could deposit energy through shocks and alter the internal thermal structure.
However, mergers need not necessarily prevent compactification, since the increase in mass may also strengthen self-gravity.
Their net effect on the evolution of our fragments therefore remains uncertain.

Finally, fragments may undergo inward migration through interactions with the surrounding disk, as investigated by \citet{2026MNRAS.545f1835L}.
The associated gravitational torques and accretion can remove orbital angular momentum and drive inward migration, although the migration rate depends on the disk structure and the adopted torque and accretion prescriptions.
If a fragment migrates inward while remaining extended, its Hill radius (see equation~\eqref{eq:hill_radius}) decreases with orbital radius at fixed fragment mass.
The fragment may therefore become tidally vulnerable if its physical radius remains comparable to or exceeds its shrinking Hill radius before compactification.
Conversely, a fragment that contracts sufficiently rapidly or gains mass may remain within its Hill radius during migration.
If it remains intact but reaches the innermost stable circular orbit before compactifying, it may instead plunge into the central black hole.
These outcomes depend on the coupled orbital and internal evolution and cannot be established from the contraction simulations alone.

Overall, our results demonstrate that the microphysical evolution of sub-solar fragments is substantially slower than a prompt dynamical collapse would suggest.
Differential shear, fragment encounters, and inward migration provide additional potential constraints on their survival during this delay.
However, determining whether these processes prevent proto-NS formation requires a consistent treatment of the fragment's evolving structure and orbital trajectory.

\section{Conclusion}\label{sec:conclusion}

In this work, we tested the microphysical viability of the sub-solar mass fragmentation hypothesis in collapsar disks \citep{2025ApJ...991L..22C}.
By utilizing exact TOV equilibrium states and 1D GR$\nu$HD simulations with multigroup M1 neutrino transport, we evaluated the thermodynamic and dynamical evolution of these theoretical fragments.
To explore whether the most optimistic conditions lead to a collapse, we approximated the fragments by neglecting intrinsic spin and disk ram pressure, employing the finite-temperature SFHo nuclear equation of state.

Our hydrostatic models demonstrate that at the high temperatures expected in collapsar disks (and needed for electron captures to reduce the disk $Y_e$/Chandrasekhar mass), sub-solar mass fragments are not gravitationally bound in hydrostatic equilibrium under our adopted optimistic assumptions.
For thermodynamic states characterized by $\rho_c \sim 10^{11}~{\rm g/cm^3}$, $T_c \gtrsim 2.6~{\rm MeV}$, and $Y_e \sim 0.05$, thermal pressure overwhelmingly dominates sub-solar gravity, meaning such theoretical fragments cannot remain self-bound in isolation and would tend to expand.
Consequently, within our model assumptions, the formation of gravitationally bound sub-solar fragments requires colder initial conditions ($T_c \lesssim 2.0~{\rm MeV}$).

However, even if we optimistically assume the formation of these colder, bound sub-solar clumps, their subsequent dynamical collapse is not realized in our simulations for the lowest-mass models.
As the fragment contracts and the core density exceeds $\rho_c \gtrsim 10^{12}~{\rm g/cm^3}$, the matter becomes opaque to neutrinos.
The resulting neutrino trapping drastically stalls the cooling process.
Our GR$\nu$HD simulations reveal that even when superimposing a homologous inward velocity field at $20\%$ of the free-fall rate, the adiabatic compression effectively traps the fragment in a bloated, uncompacted state.
The lightest model that reaches the adopted proto-neutron-star density threshold ($M_b = 0.86~M_\odot$) takes $t_{\rm PNS} \gtrsim 3~{\rm s}$ to reach nuclear saturation density ($\rho_c \simeq 2\times10^{14}~{\rm g/cm^3}$), while lower-mass models do not reach this density during the simulated evolution.
At a fiducial orbital radius of $100R_g$, the characteristic shear-strain timescale is $\sim 10$--$100~{\rm ms}$ for $M_{\rm BH}=3$--$30~M_\odot$.
Thus, the marginal sub-solar model remains exposed to differential shear for at least tens to hundreds of characteristic shear times, if it remains near this orbital radius.
This comparison indicates prolonged exposure to the disk environment but does not, by itself, establish that the fragment will be disrupted before reaching proto-neutron-star densities.

Imposing extreme dynamical initial conditions fails to bypass this cooling bottleneck.
When we initialize fragments with inward velocities exceeding $80\%$ of the local free-fall rate, the extreme kinetic energy is largely thermalized at the opaque high-density core.
This triggers a violent adiabatic pressure spike and an outward hydrodynamic bounce, dynamically unbinding the outer layers.
Within the initial conditions explored, only the most massive model avoid permanent thermal bounce and proceed toward black-hole formation.
Our simulations therefore do not support prompt collapse of sub-solar fragments, even when strong initial infall is imposed.

While our TOV limits suggest that substantially more massive clumps ($M_{\rm clump} \gtrsim 2.5~{\rm M_{\odot}}$ at $T \gtrsim 4~{\rm MeV}$) could theoretically possess enough gravity to collapse into massive neutron stars or black holes, these hot configurations are highly extended, with initial radii $R \gtrsim 500~{\rm km}$.
Their large spatial extent makes them vulnerable to tidal disruption and interactions with neighboring fragments, although their actual fate depends on their orbital location and subsequent evolution.

Our results suggest that the delayed contraction is primarily associated with weak-interaction opacity and the resulting retention of thermal energy, rather than the stiffness of the dense-matter equation of state at nuclear density.
However, we have not systematically explored the dependence on the nuclear equation of state.
Additional physical effects, such as fragment spin and magnetic fields, could modify the evolution.
Rotation can provide centrifugal support, while magnetic fields may alter both the support and angular-momentum transport.
Their net effect on the thermal evolution and collapse timescale is not quantified in our present models.

The marginal sub-solar model requires $t_{\rm PNS}\gtrsim 3~{\rm s}$ to reach the adopted proto-neutron-star density threshold, substantially exceeding the local shear-strain timescale at $100R_g$.
The persistence of this delayed evolution across the centrally concentrated and uniform-density initial profiles we tested indicates that the lack of prompt collapse is not an artifact of a single assumed initial density distribution.
We therefore conclude that finite-temperature pressure support and neutrino trapping pose significant obstacles to the formation of sub-solar-mass neutron stars through collapsar-disk fragmentation.
Although the prolonged compactification times leave the fragments exposed to differential shear, encounters, and possible inward migration, determining whether these processes ultimately prevent neutron-star formation requires a consistent treatment of the fragments' internal and orbital evolution.

\section*{Acknowledgements}

We acknowledge stimulating discussions with Ariel Goobar and Jesper Sollerman on the potential existence of sub-solar mass neutron stars.

PC and SR were supported by Deutsche Forschungsgemeinschaft (DFG, German Research Foundation) under Germany's Excellence Strategy - EXC 2121 ``Quantum Universe'' - 390833306.
SR was additionally supported by the European Research Council (ERC) Advanced Grant INSPIRATION under the European Union's Horizon 2020 research and innovation programme (Grant agreement No. 101053985), by the Swedish Research Council (VR) under grant number 2020-05044, by the research environment grant ``Gravitational Radiation and Electromagnetic Astrophysical Transients'' (GREAT) funded by the Swedish Research Council (VR) under Dnr 2016-06012 and by the Knut and Alice Wallenberg Foundation under grant Dnr. KAW 2019.0112.

The results of this work were produced by utilising the GRMHD code \texttt{Gmunu}~\citep{2020CQGra..37n5015C, 2021MNRAS.508.2279C}, with multigroup M1 neutrino transport \citep{2023ApJS..267...38C}, with additional grey-transport tests \citep{2024ApJ...975..116C}.
The tabulated neutrino interactions were provided by \texttt{NuLib}~\citep{2015ApJS..219...24O}.
The data of the simulations were post-processed and visualised with 
\texttt{yt}~\citep{2011ApJS..192....9T},
\texttt{NumPy}~\citep{harris2020array}, 
\texttt{pandas}~\citep{reback2020pandas, mckinney-proc-scipy-2010},
\texttt{SciPy}~\citep{2020SciPy-NMeth} and
\texttt{Matplotlib}~\citep{2007CSE.....9...90H, thomas_a_caswell_2023_7697899}.

\section*{Data Availability}

The data underlying this article are available in the article.
 



\bibliographystyle{mnras}
\bibliography{references} 




\appendix

\section{Pure GRHD Stability and Code Validation}

\begin{figure*}[t]
    \centering
    \includegraphics[width=\textwidth]{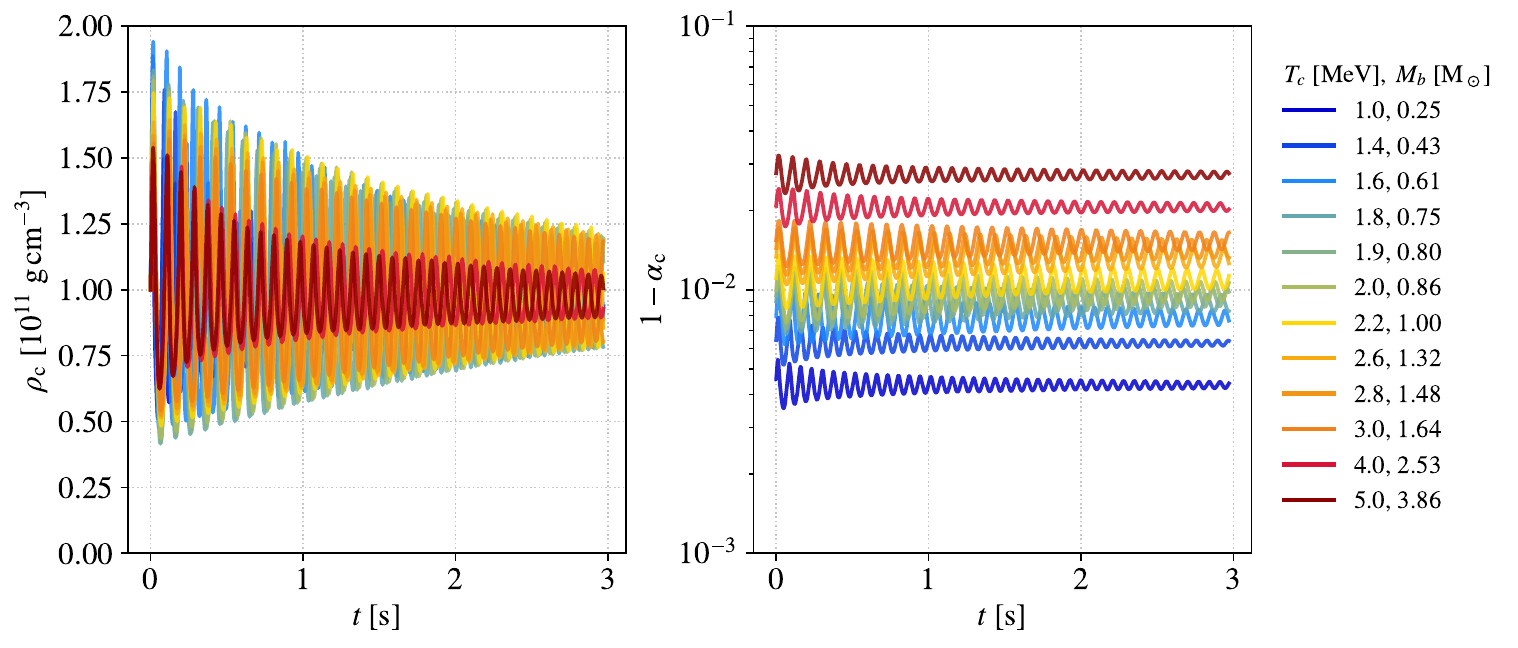}
    \caption{
        Pure general relativistic hydrodynamics (i.e. GRHD without neutrino transport) evolution of the central density $\rho_c$ (left) and central metric lapse $1 - \alpha_c$ (right) for all initial configurations, subjected to the fiducial inward velocity perturbation of $\eta = 0.2$.
        With neutrino transport disabled, compressional heating cannot be radiated away.
        Consequently, the initial kinetic energy is entirely converted into internal heat, trapping the configurations in large-amplitude, bounded acoustic oscillations.
        The strict absence of runaway collapse across all masses validates that the dynamic contraction observed in our primary models is driven exclusively by microphysical neutrino microphysics, rather than artificial numerical dissipation.
    }
    \label{fig:rho_c_purehd}
\end{figure*}

To verify that our initial TOV configurations are dynamically stable and that our numerical grid does not introduce artificial dissipation or collapse, we evolved the clumps using pure GRHD \emph{without} neutrino transport.
Both the unperturbed ($\eta = 0$, not shown) and perturbed ($\eta = 0.2$, see Figure~\ref{fig:rho_c_purehd}) models maintain stable acoustic oscillations over the full 3-second integration time, confirming that the contraction observed in our main models is driven purely by microphysical neutrino cooling rather than numerical artifacts.

\section{Robustness of the Microphysical Bottleneck}

\subsection{Spectral vs. grey Neutrino Transport}

While the studies discussed in the main text rely on multi-frequency M1 radiation transport as the primary benchmark, energy-integrated (grey) transport remains a computationally efficient tool for evaluating extreme parameter limits.
To confirm that our physical conclusions are not artifacts of energy-averaged transport, and to validate the use of grey transport in the stress tests that follow, we benchmarked our fiducial sequence ($\eta=0.2$, $\rho_c = 10^{11}\text{ g cm}^{-3}$) against our 18-group multigroup scheme.

\begin{figure*}[t]
    \centering
    \includegraphics[width=\textwidth]{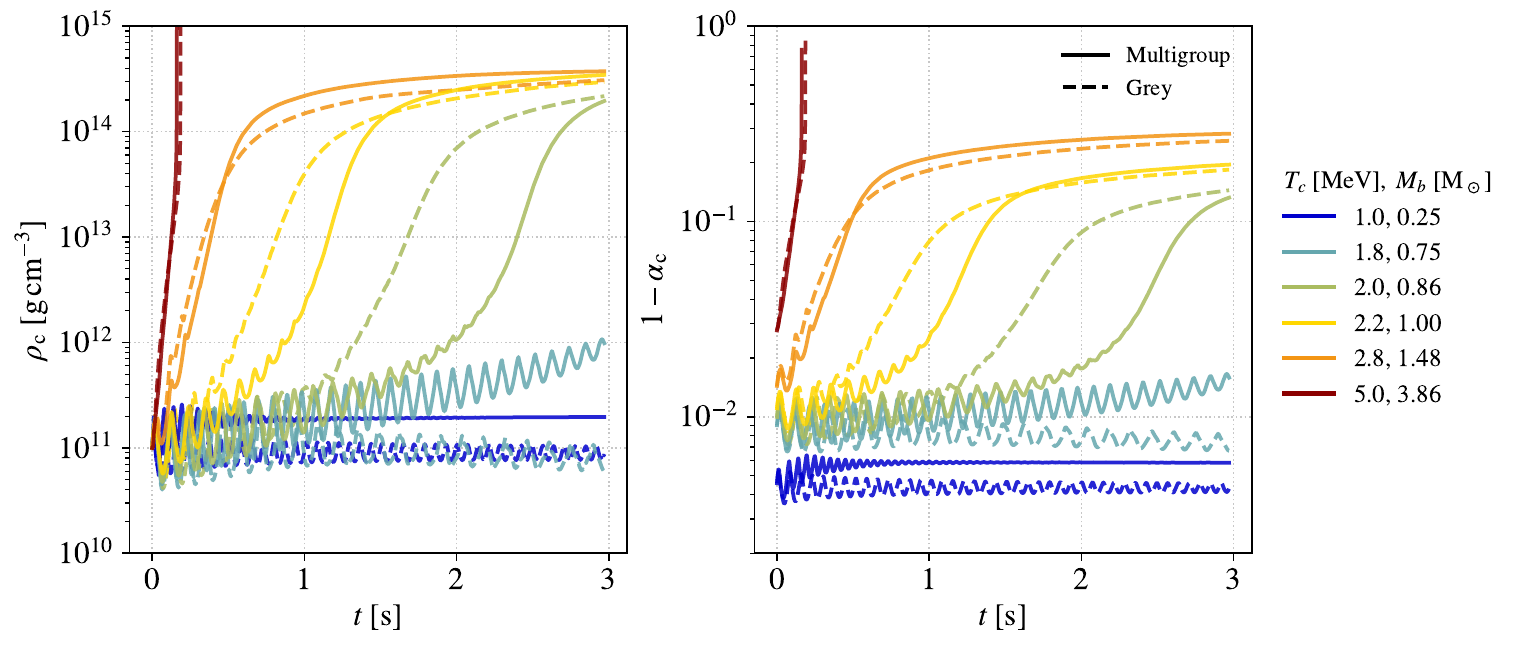}
    \caption{
        Central density $\rho_c$ (left) and central metric lapse $1-\alpha_c$ (right) evolution comparing multigroup M1 transport (solid lines) to energy-integrated grey transport (dashed lines). 
        By explicitly resolving energy-dependent opacities ($\sigma_\nu \propto E_\nu^2$) and inelastic neutrino-electron scattering, the multigroup scheme shifts the exact cooling trajectories, slightly delaying collapse for massive models ($M_b \ge 0.86 M_\odot$) while inducing a slow, late-time contraction in marginal sub-solar models ($M_b \le 0.75 M_\odot$).
        Crucially, because this late-time contraction ($t \gtrsim 2\text{ s}$) remains orders of magnitude slower than the local orbital shear timescale ($\tau_{\text{shear}} \sim 0.1\text{ s}$), the microphysical constraint ruling out prompt sub-solar neutron star formation is completely invariant between the schemes.
    }
    \label{fig:rho_c_compare}
\end{figure*}

Figure~\ref{fig:rho_c_compare} compares the temporal evolution of the central density $\rho_c$ and central lapse perturbation $1-\alpha_c$ across both transport implementations.
The primary distinction stems from how each scheme handles the quadratic energy scaling of weak-interaction cross-sections ($\sigma_\nu \propto E_\nu^2$).
Because multigroup transport explicitly resolves spectral redistribution and inelastic neutrino-electron scattering, it captures energy-dependent cooling dynamics that grey transport inherently averages out.
Depending on the initial core temperature, these spectral effects can either slightly accelerate thermal leakage via downscattering \citep{1993ApJ...410..740M, 2025PhRvD.111d3036C, 2026arXiv260529187R, 2026arXiv260627425F} in sub-solar models ($M_b \le 0.75~M_\odot$) or increase the trapping of high-energy thermal tails in heavier, hotter models ($M_b \ge 0.86~M_\odot$).

Crucially, this spectral effect does not alter the physical outcome.
Because both transport schemes yield identical stability boundaries and preserve the order-of-magnitude timescale hierarchy ($t_{\text{collapse}} \gg \tau_{\text{shear}}$), grey transport captures the essential microphysical bottleneck with high fidelity.
This quantitatively justifies deploying grey transport for the exploratory limit sweeps in Appendices~\ref{app:forced_collapse} and \ref{app:uniform_density}.

\subsection{\label{app:forced_collapse}Extreme Dynamical Infall}

To evaluate whether extreme external dynamics could bypass the microphysical cooling bottleneck and force a sub-solar fragment to collapse, we test highly dynamic initial conditions by superimposing a homologous inward velocity profile corresponding to $80\%$ of the local free-fall velocity ($\eta = 0.8$).

\begin{figure*}[t]
    \centering
    \includegraphics[width=\textwidth]{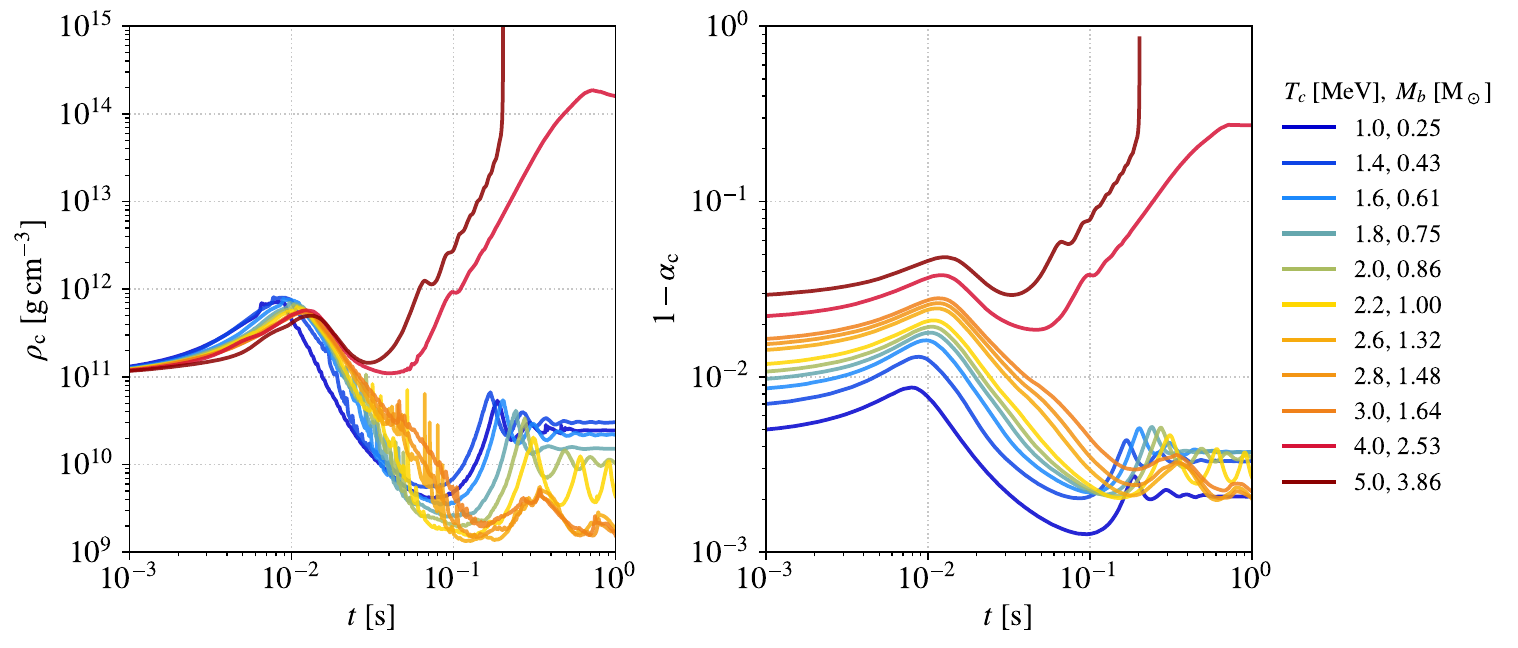}
    \caption{
        Time evolution of the central rest-mass density $\rho_c$ (left panel) and central metric perturbation $1-\alpha_c$ (right panel) on a logarithmic time scale for models initialized with an extreme inward velocity field at $80\%$ of the free-fall velocity ($\eta = 0.8$).
        At the characteristic free-fall timescale ($t \sim 10^{-2}\text{ s}$), forced compression successfully drives the central density up to $\rho_c \lesssim 10^{12} \text{ g cm}^{-3}$.
        However, rather than accelerating gravitational collapse, this massive influx of kinetic energy thermalizes and creates a violent adiabatic pressure spike.
        This overpressure drives a powerful hydrodynamic bounce in all sub-solar and intermediate-mass fragments ($M_b \le 1.64 M_\odot$), dynamically unbinding their outer layers and permanently dropping their core densities to $\sim 10^9\text{--}10^{10} \text{ g cm}^{-3}$.
        Only the initially supra-massive models ($M_b \ge 2.53 M_\odot$) possess sufficient self-gravity to survive this extreme thermal bounce and eventually proceed to black hole formation.
    }
    \label{fig:rho_c_eta8}
\end{figure*}

Figure~\ref{fig:rho_c_eta8} displays the temporal evolution of the central rest-mass density $\rho_c$ and central lapse function perturbation $1-\alpha_c$ on a logarithmic time axis.
At the characteristic free-fall timescale ($t \sim 10^{-2}\text{ s}$), forced dynamical compression successfully drives the central density up to $\rho_c \sim 10^{12}\text{ g cm}^{-3}$.
However, because the high-density core is opaque to neutrinos, this rapid inward kinetic energy cannot be radiatively removed on dynamical timescales.
Instead, the infalling kinetic energy thermalizes upon impacting the dense core, generating a violent adiabatic overpressure spike.

Rather than accelerating compactification, this pressure spike drives a powerful outward hydrodynamic bounce.
For all sub-solar and intermediate-mass configurations ($M_b \le 1.64~M_{\odot}$), this bounce dynamically unbinds the outer envelope and causes the central density to plummet permanently down to $\sim 10^9\text{--}10^{10}\text{ g cm}^{-3}$.
The fragment subsequently settles into a bloated, non-compact configuration.
Only initially supra-massive models ($M_b \ge 2.53~M_{\odot}$) possess sufficient self-gravity to overcome this violent thermal shock and eventually proceed to black hole formation.

This evolution demonstrates that assuming rapid free-fall collapse for thermalized, pressure-supported fragments is physically self-defeating.
Forcing rapid mass infall onto a hot, neutrino-trapped core strictly increases the specific entropy and inflates the envelope, rendering the fragment even more susceptible to destructive disk tidal shearing.

\subsection{\label{app:uniform_density}Structural Limits: Uniform Density Profiles}

To definitively eliminate the possibility that the failure of sub-solar fragments to collapse is an artifact of centrally condensed initial density profiles, we performed an additional suite of limiting-case simulations.
We initialized the clumps as uniform-density spheres ($\rho = 10^{11}\text{ g cm}^{-3}$) at the baseline disk temperature floor of $T = 1\text{ MeV}$ and neutron-rich ($Y_e = 0.05$), allowing them to collapse from rest ($\eta = 0$).
This top-hat configuration maximizes the initial self-gravity relative to internal thermal support, creating the most theoretically favourable conditions for rapid gravitational collapse.

\begin{figure*}[t]
\centering
\includegraphics[width=\textwidth]{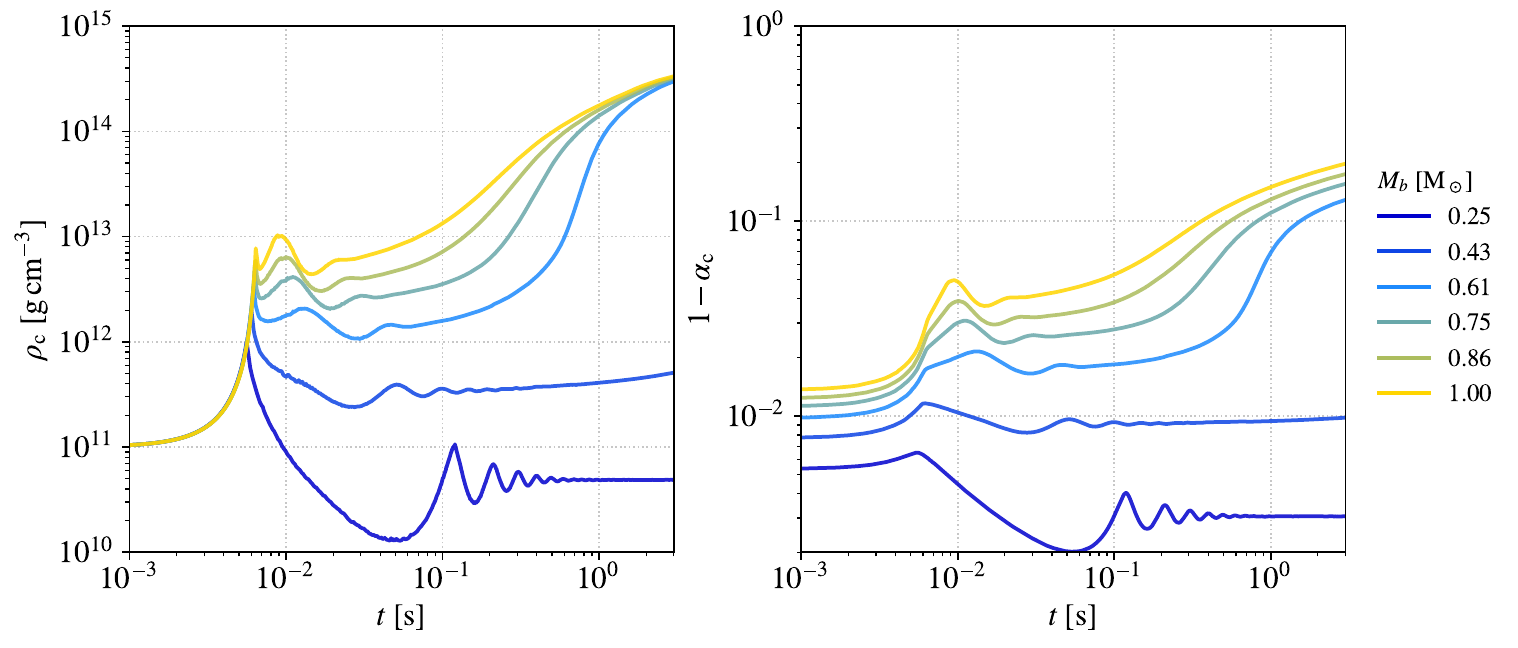}
\caption{
        Time evolution of the central rest-mass density $\rho_c$ (left panel) and central metric perturbation $1-\alpha_c$ (right panel) for models initialized as uniform-density spheres ($\rho_0 = 10^{11}\text{ g cm}^{-3}$) at $T = 1\text{ MeV}$, collapsing from rest.
        Despite maximizing the initial gravitational potential, ultra-low-mass clumps ($M_b \le 0.43~M_\odot$) undergo a permanent hydrodynamic bounce.
        Higher-mass sub-solar models ($M_b \in [0.61, 0.86]~M_\odot$) and the $1.00~M_\odot$ control model exhibit severe neutrino-trapping stalls, delaying contraction well beyond the $\sim 100\text{ ms}$ disk shearing timescale.
    }
    \label{fig:uniform_density}
\end{figure*}

As shown in Figure~\ref{fig:uniform_density}, the unopposed internal gravity drives an initial free-fall compression, with central densities briefly spiking at $t \sim 10^{-2}\text{ s}$.
However, this rapid adiabatic compression immediately generates a thermal overpressure wall.
For the lowest mass models ($M_b \le 0.43~M_\odot$), this thermal bounce is violent enough to permanently reverse the collapse, dropping the core density back down to $\sim 10^{10}\text{--}10^{11}\text{ g cm}^{-3}$.

For heavier marginal cases ($M_b \in [0.75, 0.86]~M_\odot$) and the solar-mass control ($1.00~M_\odot$), the clumps undergo an initial bounce but manage to resume slow contraction.
However, they stall upon reaching the neutrino trapping density ($\rho_c \sim 10^{12}\text{ g cm}^{-3}$).
The gravitational work of the initial free-fall is converted into trapped thermal energy, requiring the clump to slowly shed heat before compactification can proceed.

\bsp	
\label{lastpage}
\end{document}